\documentclass{ws-mo}

\usepackage{booktabs}
\usepackage[hidelinks,hypertexnames=false]{hyperref}

\makeatletter
\let\c@lemma\c@theorem
\let\c@corollary\c@theorem
\let\c@proposition\c@theorem
\let\c@definition\c@theorem
\let\c@remark\c@theorem

\@ifundefined{@kernel@refstepcounter}{}{%
  \@ifundefined{MakeLinkTarget}{}{%
    \def\@thm#1#2{%
      \@kernel@refstepcounter{#1}%
      \MakeLinkTarget{#1}%
      \@ifnextchar[{\@ythm{#1}{#2}}{\@xthm{#1}{#2}}}}}
\makeatother

\let\trimmarks\relax

\newcommand{\Z}{\mathbb Z}
\newcommand{\R}{\mathbb R}

\newcommand{\Ecyc}{E_{\mathrm{cyc}}}
\newcommand{\Gres}{G_{\mathrm{res}}}

\begin{document}

\markboth{V. Pierro}{Open Spanning Trails on Convex Grid Graphs}

\title{Linear-Time Construction of Open Spanning Trails on $D_4$-Symmetric Convex Grid Graphs}

\author{Vincenzo Pierro}
\address{Dipartimento di Ingegneria DING, Universit\`a del Sannio, Benevento, Italy\\
INFN Sez. Napoli, Gruppo Collegato di Salerno, Italy\\
\email{pierro@unisannio.it}}

\maketitle

\begin{abstract}
We study open spanning trails in grid graphs obtained by digitizing compact convex planar domains with $D_4$ symmetry.  
We give a direct geometric proof of an exact necessary and sufficient condition for the existence of an open spanning trail: apart from the trivial one-vertex case, such a trail exists if and only if the induced grid graph has no vertex of degree one.  The proof is constructive and is based on a stratified peeling of the digitized domain.  
We show that convexity and $D_4$ symmetry impose a rigid structure on the successive layers: every nonterminal 
two-dimensional layer contains a unique simple boundary cycle, while all lower-dimensional residues are confined to the coordinate axes.  
A monotone residual-connectivity theorem then allows these nested cycles and axial residues to be stitched into a single edge-simple spanning trail.
The construction yields a deterministic linear-time algorithm in the number $N$ of grid vertices.  The resulting trail has $N+O(\sqrt N)$ edges, and its length is therefore asymptotically optimal.  
Computational examples on convex domains illustrate the layer decomposition and the resulting spanning trails.
\end{abstract}


\section{Introduction}

Grid graphs are a classical setting for geometric graph algorithms.  Hamiltonian path problems in grid graphs are generally difficult, although important restricted families admit polynomial-time treatments~\cite{Itai1982,Umans1997}.  The object considered here is different: a \emph{spanning trail} is a trail that contains every vertex, so vertices may be revisited while edges may not~\cite{Veldman1986}.  Closed spanning trails are closely related to the theory of supereulerian graphs~\cite{Catlin1992}; our concern is an open spanning trail with distinct endpoints.  General existence results include sufficient conditions for spanning trails with prescribed endpoints~\cite{Catlin1987} and circumference-based conditions for $2$-connected graphs~\cite{WangXiong2019}.

For grid graphs, a directly relevant predecessor is the work of Cho and Zelikovsky~\cite{ChoZelikovsky1995}.  Their Theorems~4--5 characterize the simple polyominoes that admit spanning closed trails and give a linear-time construction; their Lemma~10 supplies open spanning trails in the exceptional dragon polyominoes.  A spanning closed trail also yields an open one by deleting a single edge.  In the leaf-free convex $D_4$ setting considered here, these results already imply existence and a linear-time construction, as explained in Remark~\ref{rem:chess-comparison}.  The present work develops a direct geometric construction with geometrically specified endpoints and a quantitative guarantee on the length of the resulting trail.

The geometric setting is the square lattice restricted to a compact planar domain.  Such discretizations arise naturally in digital geometry and morphology~\cite{KletteRosenfeld2004,Serra1982,Heijmans1994}, and related traversal problems occur in coverage-path and tool-path planning~\cite{Galceran2013,Arkin2000}.  In particular, deterministic spanning trails on symmetric convex grids arise directly in automated checks of the optical properties of precision dielectric mirrors---such as surface and coating-uniformity scans over symmetric apertures, originally motivated by circular mirror diagnostics~\cite{Pinard2017,Amico2002}---where visiting every lattice measurement site along a single continuous, edge-simple trajectory reduces positioning overhead and avoids redundant scans.
This motivation is related to the broader context of recent work on the design, fabrication, and characterization of low-noise dielectric mirror coatings for gravitational-wave detectors~\cite{Pierro2025PRD,Pierro2026PRApplied}.
A particularly transparent member of this class is the Euclidean disk,
for which repeated square-grid erosion produces nested digital boundary
cycles together with axial singular remnants.  This suggests the broader
structural question of which geometric properties, rather than a specific
metric shape, are responsible for the existence of a spanning trail.

We show that convexity and the full $D_4$ symmetry of the square are
sufficient to determine the relevant layer and routing structure.  
 For every compact convex $D_4$-symmetric domain $K$ whose
digitization contains more than one vertex,  the induced graph $G_K$ has an open spanning trail exactly when it has no degree--$1$ vertex.  
The proof remains constructive and linear in the size of the digitized graph.  In addition, the output length is $N+O(\sqrt N)$ for $N=|V_K|$, uniformly over the admissible domains.  Since every spanning trail has at least $N-1$ edges, this gives an asymptotically optimal length guarantee, independently of the running-time bound.

Four geometric ingredients underlie the construction.  
First, the graph-theoretic stratified peeling is exactly a $3\times3$ morphological erosion; a small lattice example makes the local survival rule explicit.  
Second, convexity forces every two-dimensional peeled layer to have one simple clean cycle and confines all lower-dimensional remnants to the coordinate axes.  
Third, the cardinal radii of successive layers satisfy an exact one-step nesting identity.  
Finally, convexity together with diagonal symmetry yields a one-step majorization property that prevents deadlock in a monotone residual connector.  
These facts lead to an N--S--W--E stitching strategy independent of the Euclidean norm.

The paper is organized as follows.  Section~\ref{sec:setting} introduces the square-grid model, convex $D_4$-symmetric digitizations, and open spanning trails.  Section~\ref{sec:peeling} develops the stratified peeling and proves its exact equivalence with square Minkowski erosion.  Section~\ref{sec:layers} establishes the structure of the peeled layers and the exact cardinal nesting between successive levels.  Section~\ref{sec:connector} proves the residual-connector theorem in a convex sector.  Section~\ref{sec:main} combines these ingredients to prove the main necessary-and-sufficient criterion, the linear-time constructive algorithm, and the asymptotic optimality of the trail length.  Section~\ref{sec:computation} presents computational verification and reproducible noncircular examples.  Section~\ref{sec:bands} gives a geometric interpretation of the peeled face bands and their lower-dimensional collapsed parts.  Section~\ref{sec:conclusion} summarizes the results.  \ref{app:algorithm} collects the constructive algorithm in compact form.

\section{Formal setting}\label{sec:setting}

Let $G_\infty=(\Z^2,E_\infty)$ be the infinite square-grid graph, where
\[
 \{u,v\}\in E_\infty\quad\Longleftrightarrow\quad \|u-v\|_1=1.
\]

\begin{definition}[Convex digital grid graph]
Let $K\subset\R^2$ be compact and convex with nonempty interior.  The induced digital graph is
\[
 G_K=(V_K,E_K),\qquad V_K=K\cap\Z^2,
\]
with
\[
 E_K=\bigl\{\{u,v\}\in E_\infty:u,v\in V_K\bigr\}.
\]
\end{definition}

\begin{definition}[$D_4$ symmetry]
The domain $K$ is $D_4$-symmetric if it is invariant under reflections in the coordinate axes and the two diagonals, and under rotations by multiples of $\pi/2$.  The symmetry centre is the origin.
\end{definition}

\begin{definition}[Open spanning trail]
A trail is a walk with no repeated edge.  It is spanning if it visits every vertex at least once, and open if its two endpoints are distinct.  Vertices may therefore be revisited.
\end{definition}

The Euclidean disk
\[
 D_R=\{(x,y)\in\R^2:x^2+y^2\le R^2\}
\]
is a special case.  We shall prove the following statement.

\begin{theorem}[Convex-domain criterion]\label{thm:main-criterion}
Let $K\subset\R^2$ be compact, convex and $D_4$-symmetric with nonempty interior, and assume that $G_K$ has more than one vertex.  Then the following are equivalent:
\begin{romanlist}[(iii)]
\item $G_K$ admits an open spanning trail;
\item $G_K$ has no vertex of degree~$1$.
\end{romanlist}
Whenever the condition holds, an open spanning trail can be constructed in $O(|V_K|)$ time from the digitized graph.
\end{theorem}

The necessity direction is immediate once the symmetry is used.

\begin{lemma}[Degree--$1$ obstruction]\label{lem:degree1}
If $G_K$ contains a degree--$1$ vertex, then it has no open spanning trail.
\end{lemma}

\begin{proof}
A degree--$1$ vertex visited by a trail must be one of its endpoints.  An open trail has only two endpoints.  Every noncentral vertex has a $D_4$ orbit containing at least four distinct vertices, degree is invariant under the symmetry group, and the origin cannot have degree~$1$ in a nontrivial $D_4$-symmetric induced grid graph.  Thus one degree--$1$ vertex forces at least four, which cannot all be endpoints of one open trail.
\end{proof}

\paragraph{Two convex test families}
The structural results do not require a special parametrization of the boundary.  The numerical examples use two explicit $D_4$-symmetric convex families.  The first is obtained from a decreasing concave arc in the first octant,
\begin{equation}\label{eq:profile-family}
 f_{a,q}(x)=a\left[2-\frac{x}{a}-\frac{1}{q}\left(1-\frac{x}{a}\right)^q\right],
 \qquad 0\le x\le a,\quad q>1,
\end{equation}
and then reflected across the diagonal and the coordinate axes.  Equivalently, with
$u=\min\{|x|,|y|\}$ and $v=\max\{|x|,|y|\}$, we set
\begin{equation}\label{eq:profile-domain}
 K_{a,q}=\{(x,y)\in\R^2:0\le u\le a,\ v\le f_{a,q}(u)\}.
\end{equation}
The derivative ranges from $0$ to $-1$ and the arc is concave, so the reflected boundary is convex and joins smoothly across the diagonal.  The profile examples use $q=2$, for which the generating arc reduces to the parabola
\begin{equation}\label{eq:profile-parabola}
 f_{a,2}(x)=\frac{3a}{2}-\frac{x^2}{2a},\qquad 0\le x\le a.
\end{equation}
The second family is the standard $L_p$ ball
\begin{equation}\label{eq:lp-family}
 B_{p,R}=\{(x,y)\in\R^2:|x|^p+|y|^p\le R^p\},\qquad p\ge1.
\end{equation}

\section{Exact stratified peeling as square erosion}\label{sec:peeling}

The peeling operation admits three equivalent descriptions.  At the face level, the homological boundary detects the ordinary two-dimensional perimeter.  At the graph level, the stratified boundary supplements that perimeter with one- and zero-dimensional remnants created when a boundary band collapses.  At the morphological level, removing one complete stratified layer is exactly one square erosion.

For a finite induced grid graph $G(A)$ with vertex set $A\subset\Z^2$, let $F(A)$ be the set of unit squares whose four corner vertices belong to $A$.  For an edge $e$ let $m_A(e)\in\{0,1,2\}$ denote the number of incident unit faces.

\subsection{From the homological boundary to the complete stratified layer}

\begin{definition}[Stratified boundary and peeling]
Set
\[
 E_\partial(A)=\{e:m_A(e)=1\},\qquad E_0(A)=\{e:m_A(e)=0\}.
\]
If $I(A)$ is the set of isolated vertices, define
\[
 \partial^*A=I(A)\cup\{v\in A:\text{$v$ is incident with an edge $e$ such that $m_A(e)\le1$}\}.
\]
The one-step peeling operator is
\[
 P(A)=A\setminus\partial^*A.
\]
\end{definition}

The set $E_\partial(A)$ is the ordinary boundary of the two-dimensional face complex; over $\Z_2$ it is the homological boundary of the sum of all unit faces~\cite{Hatcher2002}.  An edge in $E_0(A)$, by contrast, belongs to no face at all.  Such an edge occurs when a portion of the digital boundary has collapsed to zero width.  The isolated set $I(A)$ is the corresponding zero-dimensional case.

\begin{remark}[Relation with homological peeling]\label{rem:homological-peeling}
On every face-bearing component, $E_\partial(A)$ is exactly the homological boundary of the two-chain formed by the unit faces.  Adding $E_0(A)$ and $I(A)$ does not change that regular two-dimensional boundary; it only assigns the dimensionally collapsed pieces to the same peeling level.  Thus the stratified peeling is a conservative completion of the homological description: the clean boundary cycles are the same, while lower-dimensional spurs and isolated points are no longer left unassigned.
\end{remark}

\subsection{One peeling step: the local $3\times3$ rule}

Let
\[
 Q_1=\{-1,0,1\}^2.
\]
A vertex survives one peeling step precisely when the complete $3\times3$ lattice block centered at that vertex is still present.  This local statement is the bridge between the face-multiplicity definition above and mathematical morphology.

\begin{lemma}[One peeling step is a $3\times3$ erosion]\label{lem:peeling-erosion}
For every finite $A\subset\Z^2$,
\[
 P(A)=A\ominus_\Z Q_1=\{v\in\Z^2:v+Q_1\subseteq A\},
\]
where
\[
 A\ominus_\Z B:=\{z\in\Z^2:z+B\subseteq A\}
\]
denotes discrete erosion.  
This is the standard binary morphological erosion on the integer lattice
with structuring element $Q_1$; see, e.g., Serra~\cite{Serra1982}
and Heijmans~\cite{Heijmans1994}.
No convexity or symmetry assumption is required.
\end{lemma}

\begin{proof}
If $v+Q_1\subseteq A$, then all four unit faces incident with $v$ are present, so every incident edge has face multiplicity two.  Hence $v\notin\partial^*A$ and $v$ survives.

Conversely, let $v\in P(A)$.  Then $v$ is not isolated.  Choose one incident edge; by square-grid symmetry assume it is the East edge.  Since $v\notin\partial^*A$, this edge has multiplicity two, so the north-east and south-east faces are present.  The North and South edges of $v$ therefore exist and, again because $v\notin\partial^*A$, each has multiplicity two.  This supplies the north-west and south-west faces.  Thus all nine vertices of $v+Q_1$ belong to $A$.
\end{proof}

\begin{figure}[t]
\centering
\includegraphics[width=0.82\textwidth]{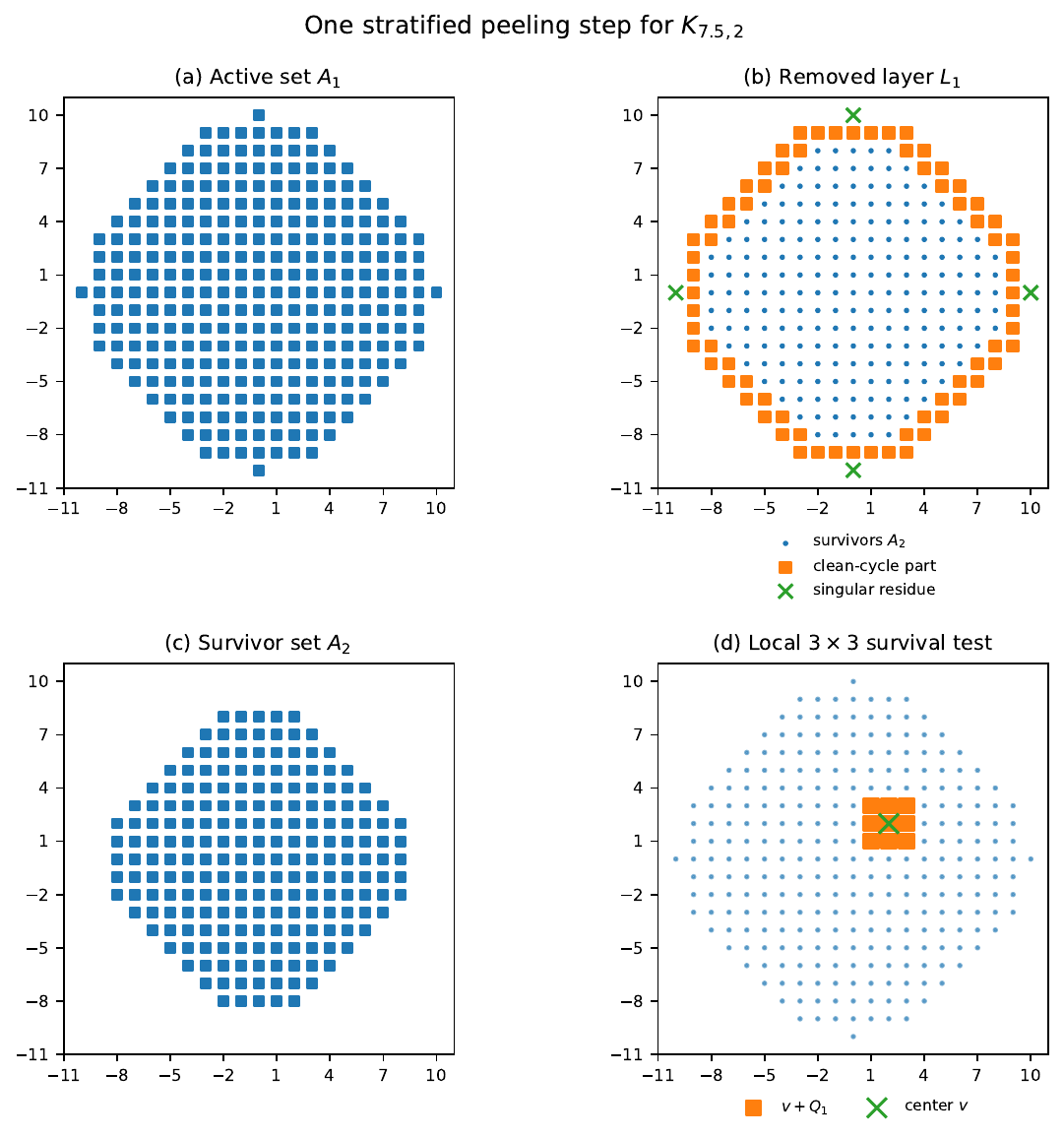}
\caption{One stratified peeling step for the profile domain $K_{7.5,2}$ generated by Eq.~\eqref{eq:profile-parabola}, i.e. by the first-octant arc $f(x)=11.25-x^2/15$ before $D_4$ symmetrization.  The displayed step is $A_1\to A_2$.  (a) Active set $A_1$.  (b) Removed layer $L_1=A_1\setminus A_2$: square markers are the clean-cycle part and crosses are the zero-face axial residue; dots are the survivors.  (c) Survivor set $A_2$.  (d) Local morphological criterion: $v$ survives precisely when the complete block $v+Q_1$ is contained in $A_1$.}
\label{fig:one-step-peeling}
\end{figure}

Figure~\ref{fig:one-step-peeling} gives a small noncircular instance of the local rule.  Panel~(b) separates the removed layer into its clean-cycle part and the axial singular residue, while panel~(d) displays the $3\times3$ structuring block around one surviving vertex, exactly as required by Lemma~\ref{lem:peeling-erosion}.

\subsection{Iteration and the Minkowski interpretation}

For $t\ge0$, write
\[
 Q_t=[-t,t]^2\cap\Z^2.
\]
For subsets of $\Z^2$, the standard composition law for erosions is
\[
 (A\ominus_\Z B)\ominus_\Z C=A\ominus_\Z(B\oplus C),
\]
where $B\oplus C=\{b+c:b\in B,\ c\in C\}$ is the Minkowski sum~\cite{Serra1982,Heijmans1994}.  Since
\[
 Q_s\oplus Q_t=Q_{s+t},
\]
iterating the local rule gives a closed expression for every active set.

\begin{corollary}[Exact discrete evolution]\label{cor:discrete-evolution}
If $A_0=A$ and $A_{t+1}=P(A_t)$, then
\[
 A_t=A\ominus_\Z Q_t\qquad(t\ge0).
\]
\end{corollary}

\begin{figure}[t]
\centering
\includegraphics[width=0.94\textwidth]{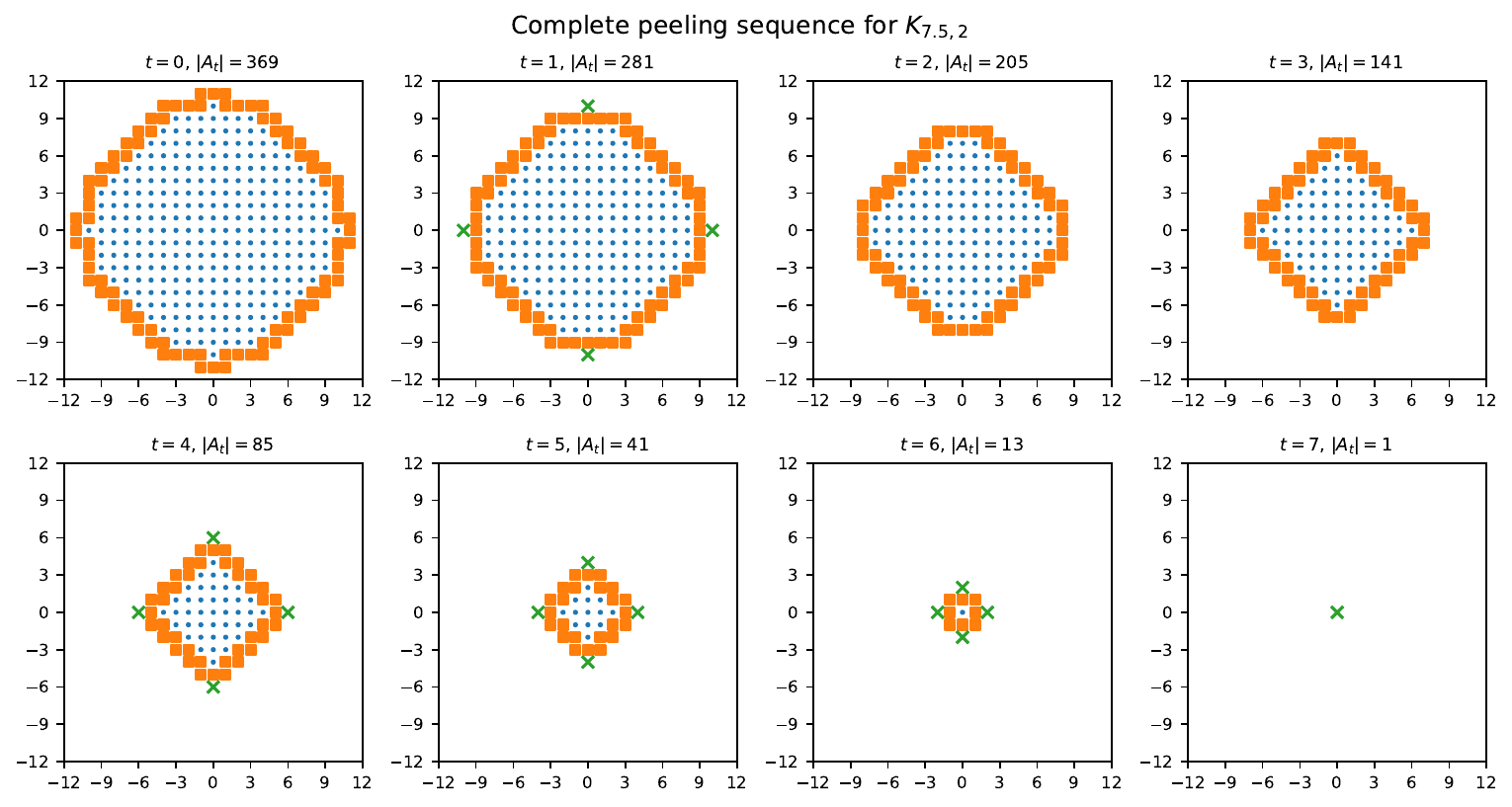}
\caption{Complete stratified peeling of the same profile domain $K_{7.5,2}$, generated by $f(x)=11.25-x^2/15$ in the first octant and then $D_4$-symmetrized.  The panels show all depths $t=0,\ldots,7$ on a common spatial scale.  At each depth, square markers denote the clean-cycle part of the removed layer, crosses denote the singular axial residue, and dots denote the surviving set $A_{t+1}$.  The sequence terminates at the origin.}
\label{fig:small-peeling-sequence}
\end{figure}

The complete small-domain evolution in Figure~\ref{fig:small-peeling-sequence} exhibits the two structural properties established in Section~\ref{sec:layers}: the two-dimensional part of each removed layer is a single digital cycle, and every lower-dimensional remainder lies on the cardinal axes.

For the underlying continuous convex body, let $B\subset\R^2$ and write
\[
 K\ominus B=\{z\in\R^2:z+B\subseteq K\}.
\]

\begin{lemma}[Convex digitization commutes with square erosion]\label{lem:continuous-erosion}
Let $K\subset\R^2$ be convex and $A=K\cap\Z^2$.  Then for every integer $t\ge0$,
\[
 A\ominus_\Z Q_t=\bigl(K\ominus[-t,t]^2\bigr)\cap\Z^2.
\]
\end{lemma}

\begin{proof}
If $v+[-t,t]^2\subseteq K$, then certainly $v+Q_t\subseteq K\cap\Z^2$.  Conversely, if $v+Q_t\subseteq K\cap\Z^2$, then the four corner points $v+(\pm t,\pm t)$ belong to $K$.  Their convex hull is exactly the square $v+[-t,t]^2$, and convexity places that whole square in $K$.
\end{proof}

\begin{corollary}[Exact convex-domain peeling]\label{cor:convex-peeling}
For a compact convex domain $K$ and $A_0=K\cap\Z^2$,
\[
 \boxed{A_t=\bigl(K\ominus[-t,t]^2\bigr)\cap\Z^2.}
\]
Each nonempty continuous erosion $K_t=K\ominus[-t,t]^2$ remains convex.  If $K$ is $D_4$-symmetric, then so is every $K_t$.
\end{corollary}

The formula has a useful geometric reading.  To decide whether a lattice point $v$ belongs to $A_t$, place the axis-aligned square $v+[-t,t]^2$ around it.  The point survives exactly when that entire square still fits inside $K$.  Increasing $t$ therefore moves the centers of all admissible inscribed squares inward.  On the lattice, this continuous picture and the face-based stratified peeling are exactly the same process.

\begin{remark}
The erosion identities and preservation of convexity are classical in mathematical morphology~\cite{Serra1982,Heijmans1994}; graph morphology has also been formulated directly in graph spaces~\cite{Cousty2009}.  The graph-specific observation used here is Lemma~\ref{lem:peeling-erosion}: the face-multiplicity stratified boundary is exactly the layer removed by the square erosion.
\end{remark}

\section{Layer structure and exact cardinal nesting}\label{sec:layers}

The convex erosions of Corollary~\ref{cor:convex-peeling} allow every active set to be treated by the same geometry.  We first record a strong monotonicity property.

\begin{lemma}[Rectangular down-closure]\label{lem:downclosure}
Let $A=K\cap\Z^2$, where $K$ is convex and symmetric under reflection in both coordinate axes.  If $(x,y)\in A$ and $|u|\le|x|$, $|v|\le|y|$, then $(u,v)\in A$.
\end{lemma}

\begin{proof}
The four reflected points $(\pm x,\pm y)$ belong to $K$.  Their convex hull is the rectangle $[-|x|,|x|]\times[-|y|,|y|]$, which is therefore contained in $K$.
\end{proof}

Suppose $A$ is a nonempty active set.  Define
\[
 a=\max\{x\ge0:(x,0)\in A\}
\]
and, with $b=0$ if the row $y=1$ is empty,
\[
 b=\max\bigl(\{x\ge0:(x,1)\in A\}\cup\{0\}\bigr).
\]
If faces are present, let $C(A)$ be the graph formed by the one-face edges $E_\partial(A)$ and their endpoints, and set
\[
 \mathcal S(A)=\partial^*A\setminus V(C(A)).
\]
If no face is present, set $C(A)=\varnothing$.

\begin{theorem}[Exact layer structure]\label{thm:layer-structure}
Let $K$ be compact, convex and $D_4$-symmetric and let $A=K\cap\Z^2$ be nonempty.
\begin{alphlist}[(b)]
\item If $b=0$, then $A$ is the $D_4$-symmetric cross
\[
 A=\{(x,0):|x|\le a\}\cup\{(0,y):|y|\le a\},
\]
contains no unit face, and is completely removed at the next peeling step.
\item If $b\ge1$, then $C(A)$ is one simple $D_4$-symmetric cycle, meeting the four half-axes at $(\pm b,0)$ and $(0,\pm b)$.  The zero-face edges are exactly the four terminal axial segments from radius $b$ to radius $a$.  Hence
\[
 \mathcal S(A)\subseteq\{(x,y):xy=0\},
\]
and the vertex set of the $2$-core of the subgraph induced by $\partial^*A$ is exactly $V(C(A))$.
\end{alphlist}
\end{theorem}

\begin{proof}
For $j=0,1,\dots,a$ define
\[
 r_j=\max\{x\ge0:(x,j)\in A\}.
\]
Lemma~\ref{lem:downclosure} gives $r_0\ge r_1\ge\cdots\ge r_a\ge0$.
If $b=0$, any off-axis point would force $(1,1)\in A$ by down-closure, a contradiction.  Thus $A$ is the stated cross.

Assume $b\ge1$.  Then diagonal symmetry and down-closure give
\[
 r_j\ge1\quad\Longleftrightarrow\quad j\le b.
\]
In the first quadrant, a unit square with lower-left corner $(i,j)$ is a face exactly when $(i+1,j+1)\in A$, equivalently
\[
 0\le j<b,\qquad 0\le i<r_{j+1}.
\]
The face set is therefore a Ferrers polyomino: each horizontal row is an initial interval and row lengths are nonincreasing.  Its north-east exterior boundary is one monotone staircase from $(0,b)$ to $(b,0)$ using only East and South steps.  Reflecting this staircase by $D_4$ gives a single simple closed grid curve, precisely the one-face boundary $C(A)$.

A horizontal edge away from the $x$-axis has at least one incident face by rectangular down-closure; similarly a vertical edge away from the $y$-axis has at least one incident face.  Hence all zero-face edges are axial.  On the positive $x$-axis, the edge $\{(x,0),(x+1,0)\}$ has two incident faces exactly for $x<b$, and zero faces for $b\le x<a$.  The other half-axes follow by symmetry.  Each such zero-face segment is attached to the clean cycle only at its inner endpoint.  Indeed, for $x>b$ the definition of $b$ gives $(x,1)\notin A$, and reflection gives $(x,-1)\notin A$, so the corresponding axial layer vertex has no off-axis neighbour.  Thus the four singular pieces are pendant paths.  Iterative deletion of vertices of degree below two removes these paths from their tips inward, while every vertex of $C(A)$ retains its two cycle neighbours.  Hence the vertex set of the $2$-core is exactly $V(C(A))$.
\end{proof}

Let $A_t$ be the active sets from Corollary~\ref{cor:convex-peeling}, let
\[
 T=\max\{t:A_t\ne\varnothing\},
\]
and, for $0\le t\le T$, let $a_t$ be the nonnegative axis radius of $A_t$ and $b_t$ the parameter $b$ defined above for $A=A_t$.  Thus, for $t<T$, $b_t$ is the positive axis intersection radius of the clean cycle $C_t$, while $b_T=0$.  Define the original first-quadrant row profile
\[
 \rho(j)=\max\{x\ge0:(x,j)\in A_0\}.
\]

\begin{lemma}[Shifted row profile]\label{lem:shifted-profile}
For $x,j,t\ge0$,
\[
 (x,j)\in A_t\quad\Longleftrightarrow\quad(x+t,j+t)\in A_0.
\]
Consequently, whenever the row $y=j$ of $A_t$ is nonempty,
\[
 \rho_t(j)=\rho(t+j)-t.
\]
\end{lemma}

\begin{proof}
The forward implication follows from $A_t=A_0\ominus_\Z Q_t$ by testing the north-east corner.  Conversely, if $(x+t,j+t)\in A_0$, then every point of $(x,j)+Q_t$ has coordinatewise absolute values no larger than those of $(x+t,j+t)$.  Lemma~\ref{lem:downclosure} therefore places the whole block in $A_0$.
\end{proof}

\begin{theorem}[Exact cardinal nesting]\label{thm:cardinal-nesting}
For every $0\le t<T$,
\[
 a_t=\rho(t)-t,\qquad b_t=\rho(t+1)-t.
\]
Hence
\[
 \boxed{a_{t+1}=b_t-1},
\]
\[
 a_t-b_t=\rho(t)-\rho(t+1)\ge0,
\]
and
\[
 b_0>b_1>\cdots>b_{T-1}>a_T\ge0.
\]
Moreover, on each coordinate half-axis the $t$-th layer occupies one consecutive block, from radius $b_t$ through radius $a_t$.  No clean cycle contains a coordinate-axis edge.
\end{theorem}

\begin{proof}
For $t<T$, the formulas for $a_t$ and $b_t$ follow from Lemma~\ref{lem:shifted-profile} with $j=0$ and $j=1$, respectively.  The same lemma with $j=0$ at $t=T$ gives $a_T=\rho(T)-T$.  Thus, for $0\le t<T$,
\[
 a_{t+1}=\rho(t+1)-(t+1)=b_t-1.
\]
Also, for $0\le t<T-1$,
\[
 b_t-b_{t+1}=1+\rho(t+1)-\rho(t+2)\ge1.
\]
If $T\ge1$, the identity $b_{T-1}=a_T+1$ completes the strict nesting.  The axis-block statement follows by subtracting the axis segment of $A_{t+1}$ from that of $A_t$.  Finally, Theorem~\ref{thm:layer-structure} says that each clean cycle meets an axis at one vertex and leaves it into the adjacent quadrants, so no cycle edge lies on an axis.
\end{proof}

\begin{figure}[t]
\centering
\includegraphics[width=0.64\textwidth]{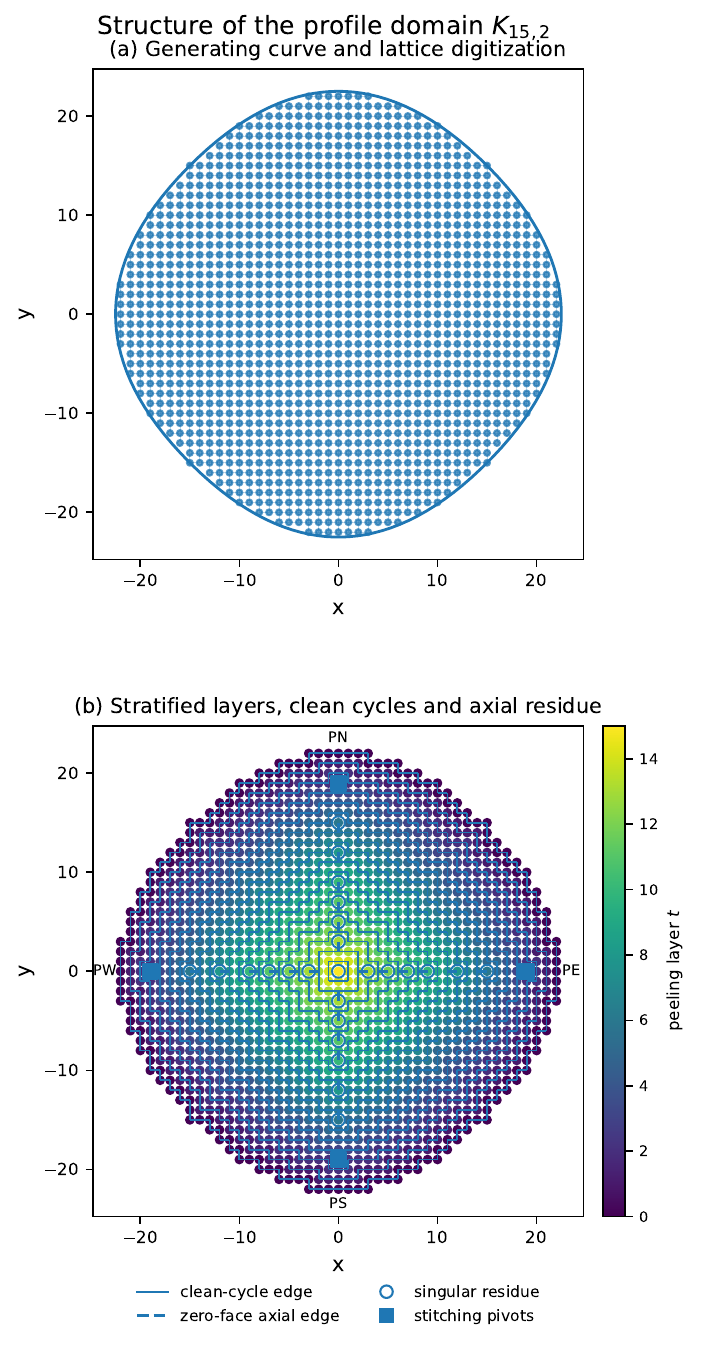}
\caption{Structure of the noncircular profile domain $K_{15,2}$.  The generating first-octant arc is the parabola $f(x)=22.5-x^2/30$ for $0\le x\le15$, followed by $D_4$ symmetrization.  (a) Continuous boundary and induced lattice digitization.  (b) Stratified layers, clean cycles, axial zero-face residue and stitching pivots.  The digitization has $1493$ vertices, $16$ peeling levels and $15$ clean cycles.}
\label{fig:structure}
\end{figure}

\section{Residual connector in a convex sector}\label{sec:connector}

Let
\[
 \Ecyc=\bigcup_{t=0}^{T-1}E(C_t),\qquad
 \Gres=(V_K,E_K\setminus\Ecyc).
\]
The next lemma isolates the geometric consequence of convexity and diagonal
symmetry that is needed by the residual-routing construction.

\begin{lemma}[Diagonal majorization]\label{lem:majorization}
Let $K$ be convex and invariant under the reflection $(x,y)\mapsto(y,x)$, and let $A=K\cap\Z^2$.  If $0\le x<y$ and $(x,y+1)\in A$, then
\[
 (x+1,y)\in A.
\]
Equivalently,
\[
 (x+1,y)\notin A\quad\Longrightarrow\quad(x,y+1)\notin A.
\]
\end{lemma}

\begin{proof}
By diagonal symmetry, $(y+1,x)\in K$.  With
\[
 \lambda=\frac{1}{y+1-x}\in(0,1),
\]
we have
\[
 (x+1,y)=(1-\lambda)(x,y+1)+\lambda(y+1,x).
\]
Convexity gives $(x+1,y)\in K$, hence in $A$.
\end{proof}

The terminal cross is necessarily microscopic.

\begin{lemma}[Terminal radius]\label{lem:terminal-radius}
The terminal radius satisfies $a_T\in\{0,1\}$.
\end{lemma}

\begin{proof}
If $a_T\ge2$, convexity of the terminal body together with the four axial points $(\pm a_T,0)$ and $(0,\pm a_T)$ forces the diamond $|x|+|y|\le a_T$ into the body, in particular $(1,1)$.  By $D_4$ symmetry and rectangular down-closure, $Q_1\subseteq A_T$.  Lemma~\ref{lem:peeling-erosion} then implies $(0,0)\in A_{T+1}$, contradicting the definition of $T$.
\end{proof}

Let
\[
 \tau=\min\Bigl(\{t\in\{0,\ldots,T-1\}:a_t>b_t\}\cup\{T\}\Bigr),\qquad p=a_\tau.
\]
Define the four stitching pivots
\[
 \widehat P_N=(0,p),\quad \widehat P_E=(p,0),\quad
 \widehat P_S=(0,-p),\quad \widehat P_W=(-p,0).
\]
If $\tau<T$, these are the outer tips of the first layer with a nonempty singular axial arm; if $\tau=T$, they are the terminal-core extremities.  In the latter case, Lemma~\ref{lem:terminal-radius} gives $p=a_T\in\{0,1\}$.

\begin{lemma}[Outermost singular pivots]\label{lem:pivots}
Assume $G_K$ has no degree--$1$ vertex.  If $p>0$, then $\tau\ge1$, the four stitching pivots are the outermost singular vertices on their respective half-axes, and the first off-axis edge from each pivot toward the adjacent quadrant exists and is residual.
\end{lemma}

\begin{proof}
If $\tau=0$ and $p>0$, then $a_0>b_0$.  Hence $(a_0,1)\notin A_0$ by the definition of $b_0$.  Diagonal symmetry gives $(1,a_0)\notin A_0$, and reflection in the $y$-axis gives $(-1,a_0)\notin A_0$.  The North neighbour of $(0,a_0)$ is absent by maximality of $a_0$, while the South neighbour exists by down-closure.  Thus the absolute North pole has degree~$1$, a contradiction.  Hence $\tau\ge1$.  For $t<\tau$ there is no singular arm, while $a_t$ strictly decreases with $t$, so the first nonempty arm is also the outermost one.  Since $A_\tau=A_{\tau-1}\ominus_\Z Q_1$, each pivot has its full $3\times3$ neighbourhood in $A_{\tau-1}$; in particular the first off-axis neighbour exists.  The pivot itself is not on a clean cycle, so that edge is residual.
\end{proof}

Starting at $\widehat P_N$, consider the deterministic rule
\[
 v\mapsto
 \begin{cases}
 v+(1,0),&\text{if the East edge is residual},\\
 v+(0,-1),&\text{otherwise},
 \end{cases}
\]
while $v_x<v_y$.

\begin{lemma}[No deadlock]\label{lem:no-deadlock}
Under the hypotheses above, every step prescribed by the East-if-possible/South-otherwise rule is an edge of $\Gres$.
\end{lemma}

\begin{proof}
If $p=0$, no step is prescribed.  Otherwise, the first edge is East and residual by Lemma~\ref{lem:pivots}.  Let $v=(x,y)$ be a later current vertex with $0<x<y$.  The South neighbour exists by rectangular down-closure.

We first show that the East neighbour of every such reached vertex exists.  Suppose, to the contrary, that $(x+1,y)\notin A_0$.  Lemma~\ref{lem:majorization} then gives $(x,y+1)\notin A_0$.  Hence the current vertex cannot have been reached by a South move from its North neighbour; it must have been reached from the West through the residual edge
\[
 \{(x-1,y),(x,y)\}.
\]
By down-closure, the unit face immediately below this West edge is present, whereas the unit face immediately above it is absent because $(x,y+1)\notin A_0$.  The West edge therefore has face multiplicity one in $A_0$ and belongs to the outer clean cycle $C_0$.  This contradicts the fact that the edge just used is residual.  Thus the East neighbour always exists along the interior part of the greedy path.

If the East edge is residual, the prescribed East step is available.  Otherwise, the East edge belongs to a clean cycle.  Since the cycle in the open first quadrant is a monotone staircase oriented from North to East, each internal vertex has exactly one outgoing cycle edge, either East or South.  Therefore, the South edge cannot belong to the same cycle.  Clean cycles are vertex-disjoint, so the South edge belongs to no other clean cycle.  Since the South neighbour exists, the South edge is residual.  Hence the rule never deadlocks.
\end{proof}

\begin{theorem}[Residual connector]\label{thm:connector}
Assume $G_K$ has no degree--$1$ vertex.  There exists an edge-simple residual path from $\widehat P_N$ to $\widehat P_E$ whose internal vertices lie in the open first quadrant.  By $D_4$ symmetry there is an edge-simple residual path
\[
 \Gamma_{SW}:\widehat P_S\longrightarrow\widehat P_W
\]
whose internal vertices lie in the open South-West quadrant.  These connectors use no coordinate-axis edge.
\end{theorem}

\begin{proof}
If $p=0$ the connector is empty.  Otherwise run the greedy rule from $\widehat P_N$.  By Lemma~\ref{lem:no-deadlock}, every prescribed step is a residual edge.  At $v=(x,y)$ define $\Delta=y-x$.  Both an East step and a South step decrease $\Delta$ by exactly one.  Starting from $\Delta=p$, the path reaches the diagonal after exactly $p$ steps, never leaves the closed first quadrant, and cannot repeat a vertex.  Let $q=(k,k)$ be the diagonal endpoint.  Reflect the first half-path across $x=y$ and reverse it to obtain the second half from $q$ to $\widehat P_E$.  The two halves share no edge because a square-grid edge cannot lie on the diagonal.  By Lemma~\ref{lem:pivots} the first edge leaves the axis immediately; thereafter all internal vertices are off-axis.  Central rotation gives the South-West connector.
\end{proof}

\section{Main theorem and linear-time construction}\label{sec:main}

The clean cycles, the residual connector, and the axial residue combine into one spanning trail.

\begin{theorem}[Global stitching]\label{thm:global-stitching}
Assume that $G_K$ has more than one vertex and no degree--$1$ vertex.  Then an open spanning trail from the absolute North pole $N^{\max}=(0,a_0)$ to $\widehat P_E$ is obtained by the following three stages.
\begin{enumerate}[(III)]
\renewcommand{\theenumi}{\Roman{enumi}}
\item \textbf{Vertical cycle sweep.} Move South on the $y$-axis.  Whenever $N_t=(0,b_t)$ is first reached, traverse the entire clean cycle $C_t$ once and return to $N_t$, then continue South until $\widehat P_S$.
\item \textbf{South-West residual connector.} Traverse $\Gamma_{SW}$ from $\widehat P_S$ to $\widehat P_W$.
\item \textbf{Horizontal sweep.} Move East on the $x$-axis from $\widehat P_W$ to $\widehat P_E$.
\end{enumerate}
No edge is repeated and every vertex is visited.
\end{theorem}

\begin{proof}
The full coordinate-axis segments exist by $D_4$ symmetry and down-closure.  By Theorem~\ref{thm:cardinal-nesting}, the strict inequalities $b_0>b_1>\cdots>b_{T-1}$ ensure that the vertical sweep encounters the clean cycles in peeling order.  Distinct clean cycles lie in distinct layers and are edge-disjoint; none uses an axis edge.  Thus Stage~I is edge-simple.

The connector of Stage~II is residual, hence uses no clean-cycle edge, and Theorem~\ref{thm:connector} states that it uses no axis edge.  Stage~III uses horizontal axis edges, while the axial part of Stage~I uses vertical ones.  The stages may revisit the origin, but a trail forbids repeated edges, not repeated vertices.  Hence the three stages are pairwise edge-disjoint.

The peeling partitions the vertex set into clean-cycle vertices, singular axial residues, and the terminal axial set.  Stage~I traverses every clean cycle.  By Lemma~\ref{lem:pivots}, the stitching pivots are the outermost singular vertices; Stages~I and III therefore cover every singular and terminal axial vertex.  Thus the walk is spanning.

Finally, the start and end vertices are distinct.  If $p>0$ this is immediate.  If $p=0$, Stages~II and III are empty and the trail ends at the origin, while the nontrivial $D_4$-symmetric graph has a nonzero North pole.  The trail is therefore open.
\end{proof}

Theorem~\ref{thm:main-criterion} now follows from Lemma~\ref{lem:degree1} and Theorem~\ref{thm:global-stitching}.

\begin{remark}[Euclidean disks]\label{rem:euclidean-disks}
For a Euclidean disk of radius $R\ge1$, the general criterion reduces to the explicit condition
\[
    R^2\ge\lfloor R\rfloor^2+1,
\]
since only the four extreme axial vertices can have degree one, and their lateral neighbours belong to the disk precisely when this inequality holds. This provides an immediate solvability test for circular scanning domains.
\end{remark}

\subsection{Linear-time implementation}

Let $N=|V_K|$ and assume the digitized graph is given.  Since the square grid has bounded degree, the complete construction is linear.

The stratified layers need not be found by rescanning the whole graph after every peel.  Lemma~\ref{lem:peeling-erosion} shows that exposure at the next level is determined by the $3\times3$ neighbourhood.  When a layer is removed simultaneously, only vertices within Chebyshev distance one can become newly exposed.  A queue-based implementation therefore performs only a constant number of local face and neighbourhood updates per vertex and edge.  The clean-cycle edges are then recovered by one scan of the face multiplicities.  Since distinct layers partition the vertices, the total work is $O(N)$.

The output stage is also linear.  The clean cycles are edge-disjoint and contain $O(N)$ edges in total.  The two axial sweeps and the residual connector contain at most $O(N)$ edges, and the connector itself is produced by one greedy step per visited vertex.  Hence preprocessing plus output generation is $O(N)$.

\begin{proposition}[Complexity]\label{prop:complexity}
Given the digitized induced graph $G_K$, the criterion and, in the solvable case, an open spanning trail can be computed in $O(|V_K|)$ time and $O(|V_K|)$ memory.
\end{proposition}

For a solvable instance, an explicit output lists at least $N-1$ edges, so the linear running-time order is optimal for this output representation.  The next result concerns the separate question of how many edges the constructed trail traverses.

\subsection{Trail length and asymptotic optimality}

\begin{proposition}[Trail length and asymptotic optimality]\label{prop:trail-length}
Under the assumptions of Theorem~\ref{thm:global-stitching}, let $N=|V_K|$, $a=a_0$, and let $\ell$ be the number of edges traversed by the constructed trail.  Then
\begin{equation}\label{eq:trail-length-exact}
 \ell=N-3a-1+4T+5p,
\end{equation}
and
\begin{equation}\label{eq:trail-length-bound}
 N-1\le\ell\le N-1+6a,
 \qquad N\ge2a^2+2a+1.
\end{equation}
Consequently, $\ell=N+O(\sqrt N)$.  If $\ell_{\min}$ denotes the minimum length of any open spanning trail in $G_K$, with unrestricted endpoints, then
\begin{equation}\label{eq:trail-length-optimality}
 1\le\frac{\ell}{\ell_{\min}}
 \le1+\frac{6a}{N-1}
 =1+O(N^{-1/2}).
\end{equation}
The bounds are uniform over the admissible convex $D_4$-symmetric digitizations.
\end{proposition}

\begin{proof}
The vertical axial sweep has $a+p$ edges, the residual connector has exactly $2p$ edges by the construction in Theorem~\ref{thm:connector}, and the horizontal sweep has $2p$ edges.  Therefore
\[
 \ell=\sum_{t=0}^{T-1}|E(C_t)|+a+5p.
\]
The clean cycles are vertex-disjoint, contain all off-axis vertices, and each contains exactly four axial vertices.  There are $4a+1$ vertices on the two coordinate axes altogether.  Since every clean cycle is simple,
\[
 N=\sum_{t=0}^{T-1}|E(C_t)|+4a+1-4T.
\]
Combining these identities proves Eq.~\eqref{eq:trail-length-exact}.

Cardinal nesting gives $T\le a$, while $p\le a$, and hence $\ell\le N-1+6a$.  Every spanning trail on $N$ vertices has at least $N-1$ edges.  Finally, convexity and the four axial extreme vertices imply that $K$ contains the diamond $|x|+|y|\le a$, whose lattice-point count is $2a^2+2a+1$.  Thus $a=O(\sqrt N)$, and the optimality estimate follows from $N-1\le\ell_{\min}\le\ell$.
\end{proof}

\begin{remark}[Comparison with the chess-colouring construction]\label{rem:chess-comparison}
The absence of degree--$1$ vertices implies $a_0=b_0$.  By rectangular down-closure and Theorem~\ref{thm:layer-structure}, every edge then belongs to a unit face, the faces are connected through shared edges and have no holes, and the outer boundary is a simple cycle.  Thus $G_K$ is a simple polyomino in the terminology of Cho and Zelikovsky~\cite{ChoZelikovsky1995}.  Their existence results therefore apply.  If $a_0=1$, the graph is the $3\times3$ block covered by their Lemma~10.

Suppose now that $a=a_0\ge2$.  Their direct chess-colouring construction in the proof of Theorem~5 applies without the reduction procedures.  Indeed, for an interior horizontal or vertical edge, rectangular down-closure places the endpoint closer to the relevant coordinate axis in the interior vertex set $A_1$.  Hence no interior edge has both endpoints on the boundary: there are no \emph{necks}.  Moreover, $A_1$ is connected and has axial radius $a_1=a-1\ge1$, so every interior vertex has an interior neighbour: there are no \emph{eyes}.

Each of the $2a+1$ nonempty rows is an interval of lattice vertices, and the same holds for columns.  Therefore
\[
 |E_K|=2N-4a-2.
\]
The outer clean cycle has $8a$ edges, since each quadrant contributes a monotone staircase of length $2a$.  In the initial chess colouring, every interior edge separates a black cell from a white one.  The exterior edges and the subsequent recolouring of cells incident with degree--$2$ boundary vertices affect only $O(a)$ edges.  Thus the connected spanning Eulerian subgraph defined by the black--white interfaces has $2N+O(a)$ edges.  Deleting one edge keeps it connected and yields an open spanning trail, because a connected Eulerian graph has no bridges.  If $\ell_{\mathrm{chess}}$ denotes the length of this open output, Proposition~\ref{prop:trail-length} gives
\begin{equation}\label{eq:chess-comparison}
 \ell_{\mathrm{chess}}=2N+O(\sqrt N),
 \qquad
 \frac{\ell}{\ell_{\mathrm{chess}}}
 =\frac12+O(N^{-1/2}).
\end{equation}
This comparison concerns the edge count of that specific chess-colouring output followed by one edge deletion, with no subsequent shortening and no requirement that the two constructions have the same endpoints.  Both algorithms take $O(N)$ time; Eq.~\eqref{eq:chess-comparison} does not compare their running-time constants or further optimizations of the earlier construction.
\end{remark}

\begin{figure}[t]
\centering
\begin{minipage}[t]{0.49\textwidth}
\centering
\includegraphics[width=\linewidth]{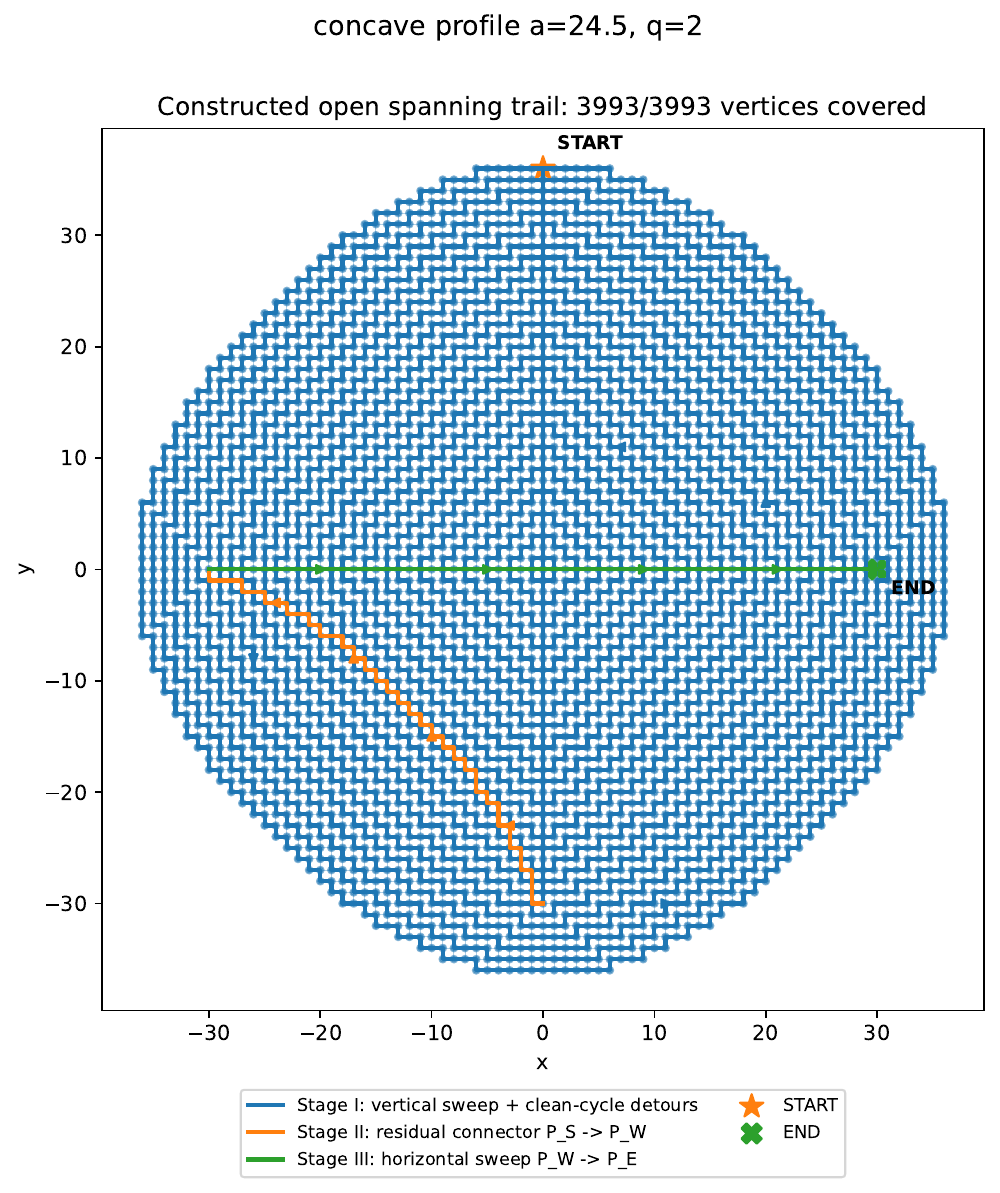}
\end{minipage}\hfill
\begin{minipage}[t]{0.49\textwidth}
\centering
\includegraphics[width=\linewidth]{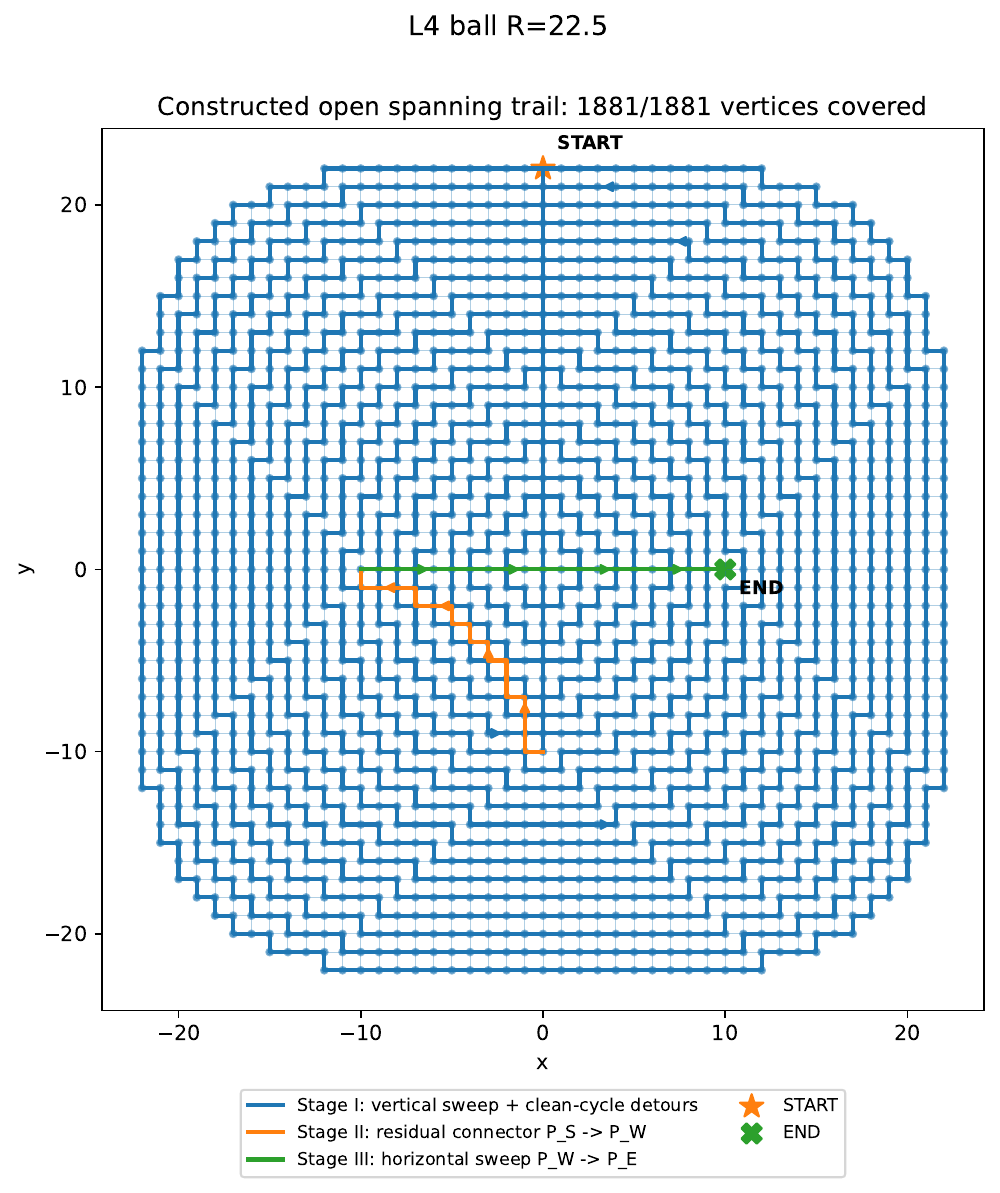}
\end{minipage}
\caption{Constructed open spanning trails on two noncircular convex $D_4$ domains.  Left: the profile domain $K_{24.5,2}$ from Eq.~\eqref{eq:profile-parabola}, generated by $f(x)=36.75-x^2/49$ and containing $3993$ lattice vertices.  Right: the $L_4$ ball $B_{4,22.5}$ from Eq.~\eqref{eq:lp-family}, containing $1881$ lattice vertices.  In both panels the blue portion is the vertical sweep with clean-cycle detours, the orange portion is the South--West residual connector, and the green portion is the final horizontal sweep.}
\label{fig:trails}
\end{figure}

\section{Computational verification and illustrations}\label{sec:computation}

The numerical experiments use the explicit families in Eqs.~\eqref{eq:profile-domain} and~\eqref{eq:lp-family}.  Figures~\ref{fig:one-step-peeling} and~\ref{fig:small-peeling-sequence} use $K_{7.5,2}$; Figure~\ref{fig:structure} uses $K_{15,2}$; the left and right panels of Figure~\ref{fig:trails} use $K_{24.5,2}$ and $B_{4,22.5}$, respectively.

The independent verifier digitizes a $D_4$-symmetric domain, reconstructs the peeling directly from local face multiplicities, extracts clean cycles and singular residues, and only afterwards checks the structural identities.  It tests separately the square-erosion identity, the one-cycle layer structure, axial confinement of zero-face residue, the cardinal relation $a_{t+1}=b_t-1$, diagonal majorization, the no-deadlock residual connector, and the final edge-simple spanning trail.

Table~\ref{tab:examples} reports representative cases.  The disk row is included as a familiar convex $D_4$-symmetric benchmark.
The next three rows are genuinely noncircular solvable examples.  
The last row illustrates the necessity branch: the $L_4$ ball at $R=23$ has four degree--$1$ axis vertices, 
so the program correctly reports obstruction without attempting the constructive stages.

\begin{table}[t]
\setlength{\tabcolsep}{3pt}
\tbl{Representative computational checks.  Here ``layers'' denotes the number $T+1$ of nonempty active sets $A_0,\ldots,A_T$, while ``cycles'' denotes the number $T$ of nonempty clean cycles $C_0,\ldots,C_{T-1}$.\label{tab:examples}}
{\begin{tabular}{lrrrrrc}
\toprule
Domain & $|V|$ & $|E|$ & layers & cycles & deg--1 & result\\
\midrule
Circle $R=6.5$ & 137 & 248 & 5 & 4 & 0 & spanning trail\\
Profile $K_{15,2}$ & 1493 & 2896 & 16 & 15 & 0 & spanning trail\\
Profile $K_{24.5,2}$ & 3993 & 7840 & 25 & 24 & 0 & spanning trail\\
$L_4$ ball $R=22.5$ & 1881 & 3672 & 19 & 18 & 0 & spanning trail\\
$L_4$ ball $R=23$ & 1929 & 3764 & 20 & 19 & 4 & obstructed\\
\bottomrule
\end{tabular}}
\end{table}

For each tested domain, the checker reconstructs the peeling from face multiplicities instead of using the profile formulas to generate the layers.  
The identities in Sections~\ref{sec:peeling}--\ref{sec:connector} are therefore compared with independently obtained discrete data.

\section{Geometric interpretation of the peeled bands}\label{sec:bands}

Let $F(A_t)$ denote the unit faces of the active set.  The corresponding $t$-th peeled face band is
\[
 SB_t=F(A_t)\setminus F(A_{t+1}).
\]
Away from the principal axes, Theorem~\ref{thm:layer-structure} shows that the band has a regular two-dimensional boundary represented by the clean cycle.  On an axis, a band may lose all local face area while a zero-face segment remains.  The stratified formulation records this lower-dimensional collapsed part in the same peeling level.  This is precisely why the square erosion gives a complete layer partition whereas a purely homological boundary sees only the face-bearing part.

\section{Conclusion}\label{sec:conclusion}

We established an open-spanning-trail construction for the full class of grid graphs obtained from compact convex $D_4$-symmetric planar domains.  
The decisive reduction is morphological: the stratified peeling equals repeated square erosion, and convexity makes the continuous and discrete erosions commute at lattice points.  The resulting active sets remain convex and $D_4$-symmetric.

The geometry of every layer is then rigid.  Each nonterminal layer has one simple clean cycle and at most four pendant axial residues; consecutive cardinal radii satisfy $a_{t+1}=b_t-1$.  Convexity and diagonal symmetry further imply the diagonal-majorization lemma that prevents deadlock in the monotone residual connector.  These ingredients are sufficient for the global N--S--W--E stitching, yielding a direct geometric proof of the exact criterion: absence of degree--$1$ vertices is both necessary and sufficient for an open spanning trail.

The resulting trail has $N+O(\sqrt N)$ edges and is asymptotically optimal in length, while its explicit construction takes $O(N)$ time.  The existence and linear-time conclusions are consistent with the earlier polyomino results of Cho and Zelikovsky~\cite{ChoZelikovsky1995}; the present construction additionally provides the exact length identity in Proposition~\ref{prop:trail-length}.  On the admissible domains with $a_0\ge2$, its length is asymptotically half that of the specific direct chess-colouring output discussed in Remark~\ref{rem:chess-comparison}.

The present result does not automatically extend to arbitrary orthoconvex or nonconvex digital sets.  Convexity enters at several stages of the argument, including the continuous--discrete erosion identity, rectangular down-closure, the Ferrers structure of the peeled layers, the terminal-radius argument, and diagonal majorization.  Among these, down-closure and diagonal majorization provide the key local mechanisms behind the layer structure and the residual routing.  A natural next question is to characterize the broader class of nonconvex or merely lattice-admissible domains for which an analogous residual connector still exists.

\appendix
\section{Constructive algorithm in compact form}\label{app:algorithm}

The constructive algorithm consists of the following steps.
\begin{enumerate}
\item Build the stratified layers using local face multiplicities and identify every clean cycle $C_t$ and every singular axial residue.
\item Find the first singular level $\tau$ and the stitching pivots $\widehat P_N,\widehat P_E,\widehat P_S,\widehat P_W$.
\item Start at the absolute North pole.  Sweep South along the $y$-axis, traversing each clean cycle once when its North intersection is encountered, and stop at $\widehat P_S$.
\item In the South-West quadrant, apply the rotated residual rule ``West if possible, otherwise North'' until the appropriate diagonal is reached, and complete the connector to $\widehat P_W$ by symmetry.
\item Sweep East on the $x$-axis from $\widehat P_W$ to $\widehat P_E$.
\end{enumerate}
Under the no-degree--$1$ condition, all five steps are well defined and their concatenation is an open spanning trail.

\section*{Acknowledgments}
The author thanks the University of Sannio and INFN Sezione di Napoli, Gruppo Collegato di Salerno, for institutional support.  Special thanks are due to Dr. Massimo Pezzali for inspiration and intellectual encouragement throughout this study.

\end{document}